\documentclass[11pt]{article}

\usepackage[T1]{fontenc}
\usepackage[utf8]{inputenc}
\usepackage{amsmath,amsthm}
\IfFileExists{mathabx.sty}{\usepackage{mathabx}}{}
\IfFileExists{bbm.sty}{\usepackage{bbm}}{} 

\usepackage[margin=1in]{geometry}
\IfFileExists{ulem.sty}{\usepackage[normalem]{ulem}}{}
\usepackage{changepage}
\usepackage{graphicx}
\usepackage{array}
\usepackage{booktabs}
\usepackage{xcolor}
\usepackage{pgfplots}
\usepackage{mathpazo}
\usepackage{tikz}
\usetikzlibrary{patterns,arrows.meta,pgfplots.patchplots,intersections,calc}
\usepgfplotslibrary{patchplots}
\pgfplotsset{width=9cm,compat=1.5.1}
\usepackage{diagbox}
\usepackage{subcaption}
\usepackage[colorlinks=true,linkcolor=blue,anchorcolor=blue,citecolor=red,urlcolor=magenta]{hyperref}

\newtheorem{theorem}{Theorem}
\newtheorem{lemma}[theorem]{Lemma}
\newtheorem{corollary}[theorem]{Corollary}

\newtheorem{question}[theorem]{Question}

\DeclareMathOperator{\spn}{span}
\DeclareMathOperator{\Tr}{Tr}

\def\C{\mathbb{C}}
\def\G{\mathcal{G}}

\def\S{\mathcal{S}}
\def\V{\mathcal{V}}

\def\0{\mathbf{0}}
\def\e{\mathbf{e}}
\newcommand{\uu}{\mathbf{u}}
\newcommand{\vv}{\mathbf{v}}
\def\x{\mathbf{x}}
\def\y{\mathbf{y}}

\let\tr\Tr

\allowdisplaybreaks[1]

\hypersetup{pdftitle={Absolutely PPT states have Schmidt number at most two},pdfauthor={Nathan Regular, Andrew Dutka, and Nathaniel Johnston}}

\author{
    Nathan Regular\thanks{Department of Chemistry and Biochemistry, Mount Allison University, Sackville, NB, E4L 1E6, Canada}, \quad
    Andrew Dutka\thanks{Dalhousie University, Halifax, NS, B3H 4R2, Canada}, \quad and \quad
    Nathaniel Johnston\thanks{Department of Mathematics and Computer Science, Mount Allison University, Sackville, NB, E4L 1E6, Canada}
}

\title{Absolutely PPT states have Schmidt number at most two}

\date{December 25, 2026}

\begin{document}

\maketitle

\begin{abstract}
    A bipartite quantum state is absolutely PPT if every global unitary conjugate of it has positive partial transpose. It is an open question whether or not every such state is separable. We make substantial progress on this problem by showing that every absolutely PPT state has Schmidt number at most $2$. On our way to proving this fact, we prove several additional results about absolute Schmidt number and the spectrum of $k$-block-positive matrices that are of independent interest. In particular, we show that every $k$-block-positive matrix has spectrum that is bounded by elementary symmetric polynomials, and we thus develop a polynomial-size semidefinite program that is sufficient for absolute Schmidt number at most $k$. As a corollary, we answer a recent question of An and Lee about absolute Schmidt number, and we find the largest purity that guarantees absolute Schmidt number at most $k$.\medskip

    \medskip
	
\end{abstract}

\section{Introduction}\label{sec:intro}

One of the central problems in quantum information theory is to develop effective methods for determining whether or not a mixed quantum state is separable \cite{W89,GT09,HHH09}. A state $\rho$ on $\C^m \otimes \C^n$ is separable if it can be decomposed in the form
\[
    \rho = \sum_{j} X_j \otimes Y_j
\]
with each $X_j$ and $Y_j$ positive semidefinite. The most well-known criterion for checking separability says that if a state is separable then it has positive partial transpose (PPT) \cite{Per96}, and the converse holds when $mn \leq 6$ \cite{Sto63,Wor76,HHH96}.

A similar problem asks for a characterization of the quantum states that are \emph{absolutely separable}: states with the property that $U \rho U^*$ is separable for every global unitary matrix $U$ \cite{KZ01,Kni03}. It is straightforward to show that every such state must be \emph{absolutely PPT (APPT)} \cite{Hil07}: $U \rho U^*$ must have positive partial transpose for every global unitary matrix $U$. Whether or not the converse implication holds is an open question:

\begin{question}[{\cite[Question~1]{AJR15}}]\label{q:appt}
    If a quantum state $\rho$ on $\C^m \otimes \C^n$ is absolutely PPT, must it be absolutely separable?
\end{question}

This question has an affirmative answer when $mn \leq 6$ since the sets of separable and PPT states coincide in these dimensions. It was also answered in the affirmative whenever $\min\{m,n\} \leq 2$ \cite{Joh13}, but all other cases remain open. Our primary contribution is to show that every absolutely PPT state is ``close'' to absolutely separable in a precise sense that we now introduce.

The \emph{Schmidt number} of a quantum state $\rho$ is the smallest positive integer $k$ such that $\rho$ is a convex combination of pure states of Schmidt rank at most $k$ \cite{TH00}. In particular, a state is separable exactly when its Schmidt number equals $1$. A state $\rho$'s \emph{absolute Schmidt number} \cite{AL26,MMGM26} is the smallest integer $k$ for which $U \rho U^*$ has Schmidt number at most $k$ for every global unitary matrix $U$. In particular, a state is absolutely separable exactly when its absolute Schmidt number equals $1$.

With this in mind, we can rephrase Question~\ref{q:appt} as follows:

\begin{question}[Equivalent to Question~\ref{q:appt}]\label{q:appt_v2}
    If a quantum state $\rho$ on $\C^m \otimes \C^n$ is absolutely PPT, must it have absolute Schmidt number $1$?
\end{question}

Some partial progress on this version of the question was obtained in \cite[Theorem~V.4]{HLLMH18}, where it was shown that absolutely PPT states all have absolute Schmidt number at most $\min\{m,n\} - 1$. Our main result significantly improves this bound:

\begin{theorem}\label{thm:main}
    If a quantum state $\rho$ on $\C^m \otimes \C^n$ is absolutely PPT then its absolute Schmidt number is at most $2$.
\end{theorem}

This result establishes a stark contrast between how Schmidt number and positive partial transposition interact in the absolute and non-absolute regimes. Significant work has been done in the non-absolute regime to try to determine the possible Schmidt numbers of PPT states \cite{YLT16,HLLMH18,SP18,PV19,KG24,Lee26,DRS26}, and recently it was shown that there exist PPT states with Schmidt number very close to $\min\{m,n\}$ \cite{JL26}. By contrast, our result shows that, in the absolute regime, the absolute Schmidt number of an absolutely PPT state is always very small (see Figure~\ref{fig:ppt_comparison}).

\begin{figure}[!htb]
    \centering
    \definecolor{snBlue}{RGB}{38,38,134}
    \definecolor{pptOrange}{RGB}{255,140,0}
    \colorlet{pptEdge}{pptOrange!75!black}
    \colorlet{pptText}{pptOrange!54!black}
    \colorlet{snTint}{snBlue!10}
    \tikzset{
        comparison/.style={
            x=1cm,y=1cm,font=\sffamily\small,
            every node/.style={inner sep=1pt,align=center,text=snBlue}
        },
        universe/.style={fill=snBlue!4,draw=snBlue,line width=.8pt},
        schmidt/.style={fill=snBlue!11,draw=snBlue,line width=.8pt},
        pptset/.style={fill=pptOrange!17,draw=pptEdge,line width=1.15pt},
        sep/.style={fill=snBlue!18,draw=snBlue,line width=.8pt}
    }

    \begin{subfigure}[t]{0.485\linewidth}
        \centering
        \resizebox{\linewidth}{!}{%
            \begin{tikzpicture}[comparison,yscale=1.05]
                \filldraw[universe] (0,0) ellipse (3.76 and 2.58);
                \node at (0,2.095) {All states};
                \filldraw[schmidt] (-.67,.055) ellipse (2.60 and 1.555);
                \filldraw[pptset] (.74,-.57) ellipse (2.45 and 1.43);
                \begin{scope}
                    \clip (-.67,.055) ellipse (2.60 and 1.555);
                    \fill[pptOrange!13!snTint] (.74,-.57) ellipse (2.45 and 1.43);
                \end{scope}
                \draw[snBlue,line width=.8pt] (-.67,.055) ellipse (2.60 and 1.555);
                \draw[pptEdge,line width=1.15pt] (.74,-.57) ellipse (2.45 and 1.43);
                \node at (-1.14,1.06) {$\mathrm{SN} \leq k$};
                \node[text=pptText,font=\sffamily\bfseries\small] at (2.47,-0.6) {PPT};
                \filldraw[sep] (-.015,-.375) ellipse (1.29 and 0.685);
                \node at (-.015,-.375) {Separable\\[1.5pt]$\mathrm{SN}=1$};
            \end{tikzpicture}%
        }
        \caption{For any fixed integer $k \geq 2$, neither the set of PPT states nor the set of states of Schmidt number at most $k$ contains the other in all dimensions.}\label{fig:ppt_ordinary}
    \end{subfigure}\hfill
    \begin{subfigure}[t]{0.485\linewidth}
        \centering
        \resizebox{\linewidth}{!}{%
            \begin{tikzpicture}[comparison,yscale=1.05]
                \filldraw[universe] (0,0) ellipse (3.76 and 2.58);
                \node at (0,2.095) {All states};
                \filldraw[schmidt] (0,-.23) ellipse (3.26 and 1.84);
                \node at (0,1.2) {Absolute $\mathrm{SN} \leq 2$};
                \filldraw[pptset] (0,-.455) ellipse (2.63 and 1.315);
                \node[text=pptText,font=\sffamily\bfseries\small] at (0,.525) {APPT};
                \filldraw[sep] (0,-.885) ellipse (1.93 and 0.675);
                \node at (0,-.90) {Absolutely separable\\[1.5pt]Absolute $\mathrm{SN}=1$};
                \node[inner sep=0pt,font=\normalsize,text=pptText] at (0,.091) {$\stackrel{\scriptstyle ?}{=}$};
            \end{tikzpicture}%
        }
        \caption{Every APPT state has absolute Schmidt number at most $2$. The sets of APPT states and absolutely separable states may coincide.}\label{fig:ppt_absolute}
    \end{subfigure}

    \caption{A schematic illustration of the relationship between positive partial transpose and Schmidt number in the (a) standard and (b) absolute regimes.}\label{fig:ppt_comparison}
\end{figure}

On the way to proving Theorem~\ref{thm:main}, we develop several results of independent interest. In Section~\ref{sec:ans_sn_gaarding}, we investigate the eigenvalues of $k$-block-positive matrices, i.e., Hermitian matrices $W$ on $\C^m \otimes \C^n$ with the property that $\Tr(W\rho) \geq 0$ whenever $\rho$ has Schmidt number at most $k$. Our main result in that section (Theorem~\ref{thm:bp_eig_garding}) shows that the vector of eigenvalues of every such matrix belongs to a particular G{\aa}rding cone.

We use this result to answer a recent question of An and Lee \cite{AL26} in Section~\ref{sec:an_lee} and to develop a sufficient condition for absolute Schmidt number at most $k$ in Section~\ref{sec:dual_garding}. When $k = 1$, this condition recovers exactly the Gurvits--Barnum ball of (absolutely) separable states \cite{GB02}. For general $k$, it can be checked via a polynomial-size semidefinite program \cite{SP15}. In Section~\ref{sec:purity}, we use this condition to determine the largest Frobenius ball of quantum states centered at the maximally mixed state in which every state has absolute Schmidt number at most $k$, thus answering a question raised in \cite[Section~VI]{MMGM26}.

Finally, in Section~\ref{sec:proof}, we use the eigenvalue bounds developed in Section~\ref{sec:k_block_pos_eig} to prove Theorem~\ref{thm:main}. Some technical lemmas used in this proof are established in Appendix~\ref{app:estimates}, and a formal verification of Theorem~\ref{thm:main} in Lean is described in Appendix~\ref{app:lean}.

\section{Absolute Schmidt number and G{\aa}rding cones}\label{sec:ans_sn_gaarding}

Much work has been done on bounding the eigenvalues of $k$-block-positive matrices \cite{Sar08,JK10,JP18,AVMRRS26}. Our main contribution in this section is to develop new bounds on these eigenvalues based on elementary symmetric polynomials, and thus (by duality) a new sufficient condition for absolute Schmidt number at most $k$.

To this end, recall that the $j$-th \emph{elementary symmetric polynomial} is the function $e_j : \mathbb{R}^d \rightarrow \mathbb{R}$ defined by
\[
    e_j(\x) := \sum_{1 \leq i_1 < \cdots < i_j \leq d} \left(\prod_{\ell=1}^j x_{i_{\ell}}\right),
\]
where $x_1$, $x_2$, $\ldots$, $x_d$ are the entries of $\x \in \mathbb{R}^d$. In particular, $e_1(\x) = x_1 + x_2 + \cdots + x_d$ and $e_d(\x) = x_1x_2\cdots x_d$. The $s$-th \emph{G{\aa}rding cone}\footnote{Some sources distinguish between \emph{open} and \emph{closed} G{\aa}rding cones. We use closed G{\aa}rding cones exclusively.} \cite{Gar59,SP15} is the set
\[
    \Gamma_s^d := \big\{ \x \in \mathbb{R}^d : e_j(\x) \geq 0 \ \text{for all} \ j \in \{1,2,\ldots,s\} \big\}.
\]
In particular, $\Gamma_d^d$ is exactly the set of vectors $\x \in \mathbb{R}^d$ with $x_j \geq 0$ for all $j$. For our purposes, we will use $d = mn$, where $m$ and $n$ are the local dimensions in $\C^m \otimes \C^n$.

We recall two standard properties of G{\aa}rding cones:

\begin{lemma}[\cite{Gar59}]\label{lem:garding_convex}
    Suppose $1 \leq s \leq d$ are integers. The G{\aa}rding cone $\Gamma_s^d$ is convex.
\end{lemma}

\begin{lemma}[Lemma~2 of \cite{JMPP22}]\label{lem:garding_deletion}
    Suppose $1 \leq i,s \leq d$ are integers and $\x^{(i)} \in \mathbb{R}^{d-1}$ is the vector that is obtained by deleting the $i$-th entry from $\x \in \mathbb{R}^d$. If $\x \in \Gamma_s^d$ then $\x^{(i)} \in \Gamma_{s-1}^{d-1}$.
\end{lemma}

\subsection{Eigenvalue bounds for \texorpdfstring{$k$}{k}-block-positive matrices}\label{sec:k_block_pos_eig}

Our main result of this section shows that the vector of the eigenvalues of any $k$-block-positive matrix is contained within a specific G{\aa}rding cone:

\begin{theorem}\label{thm:bp_eig_garding}
    Let $k,m,n \geq 1$ be integers and suppose $W$ is $k$-block-positive on $\C^m \otimes \C^n$. Denote the eigenvalues of $W$ by $\mu_1 \geq \mu_2 \geq \cdots \geq \mu_{mn}$. Then
    \[
        e_j(\mu_1, \mu_2, \ldots, \mu_{mn}) \geq 0 \qquad \text{for all} \qquad j \in \left\{1,2,\ldots,\binom{k+2}{2} - 1\right\}.
    \]
    In other words, $(\mu_1, \mu_2, \ldots, \mu_{mn}) \in \Gamma_s^{mn}$ when $s = \binom{k+2}{2} - 1$.
\end{theorem}

For our purposes, the $k = 2$ case of this theorem will be what is most useful (in which case we learn that $(\mu_1, \mu_2, \ldots, \mu_{mn}) \in \Gamma_5^{mn}$), since we are interested in Schmidt number at most $2$ and thus $2$-block positivity. However, it is worth noting that the $k = 1$ case is already known. Indeed, in this case the theorem says that if $\|W\|_{\textup{F}}$ denotes the Frobenius norm of $W$ then
\begin{align}\begin{split}\label{eq:one_bp_eigs}
    0 & \leq e_1(\mu_1, \mu_2, \ldots, \mu_{mn}) = \Tr(W) \qquad \text{and} \\
    0 & \leq e_2(\mu_1, \mu_2, \ldots, \mu_{mn}) = \frac{1}{2}\left(\Tr(W)^2 - \|W\|_{\textup{F}}^2\right),
\end{split}\end{align}
which are known inequalities for $1$-block-positive matrices \cite{SWZ08}.

\begin{proof}[Proof of Theorem~\ref{thm:bp_eig_garding}.]
    Fix an integer $1 \leq j \leq \binom{k+2}{2} - 1$ and recall \cite[page~18]{Bha97} that
    \[
        e_j(\mu_1, \mu_2, \ldots, \mu_{mn}) = \Tr(W^{\wedge j}),
    \]
    where $W^{\wedge j}$ denotes the $j$-fold wedge product of $W$ with itself. It thus suffices to show that $\Tr(W^{\wedge j}) \geq 0$. We will prove this inequality by finding an orthogonal direct sum decomposition of $(\C^m \otimes \C^n)^{\wedge j}$ such that the compression of $W^{\wedge j}$ to each summand has nonnegative trace.

    To this end, let $\G$ be the local unitary group (i.e., the group of unitary matrices of the form $U \otimes V$, where $U$ and $V$ are both unitary and act on $\C^m$ and $\C^n$, respectively). By the skew-symmetric version of Howe duality (see \cite[Section~3]{DFG26} or \cite[Section~4]{How95}), there exist mutually orthogonal $\G$-invariant irreducible subspaces $\{\V_{\lambda}\}$ such that
    \[
        (\C^m \otimes \C^n)^{\wedge j} = \bigoplus_{\lambda} \V_{\lambda},
    \]
    where the direct sum is indexed by Young diagrams $\lambda$ on $j$ cells in an $m \times n$ rectangle.

    In fact, we can describe these subspaces explicitly. Fix one such Young diagram $\lambda$ and associate each cell $(r,c)$ of $\lambda$ with the standard basis vector $\e_r \otimes \e_c$. Let $\uu_1$, $\uu_2$, $\ldots$, $\uu_j$ be these vectors in standard reading order (from left to right along each row, starting with the top row). Then $\V_\lambda$ is the span of the orbit of the wedge
    \[
        \y := \uu_1 \wedge \uu_2 \wedge \cdots \wedge \uu_j
    \]
    under the action of $\G$.

    We claim that every member of $\S_\lambda := \spn\{\uu_1, \uu_2, \ldots, \uu_j\}$ has Schmidt rank at most $k$. To see this, notice that there are $\binom{k+2}{2} > j$ pairs of positive integers $(r,c)$ with $r+c \leq k+2$, so at least one such pair $(a,b)$ is not a cell of $\lambda$. Since the rows of $\lambda$ are left-justified and weakly decreasing in length, each cell of $\lambda$ lies in the first $a-1$ rows or the first $b-1$ columns. It follows that every member of $\S_\lambda$, when viewed as a matrix, is the sum of a matrix with at most $a-1$ nonzero rows and one with at most $b-1$ nonzero columns. Every such matrix has rank at most $(a-1) + (b-1) \leq k$, so every member of $\S_\lambda$ has Schmidt rank at most $k$, as claimed.

    Since local unitaries preserve Schmidt rank, every member of $U\S_\lambda$ also has Schmidt rank at most $k$. Since $W$ is $k$-block-positive, its compression to $U\S_\lambda$ is thus positive semidefinite. For $U \in \G$, write $\y_U := U^{\wedge j}\y = (U\uu_1) \wedge (U\uu_2) \wedge \cdots \wedge (U\uu_j)$. By the formula for the inner product of two wedges \cite[Exercise~I.5.1]{Bha97}, we thus have
    \[
        \y_U^* W^{\wedge j} \y_U = \det\left(\big[(U\uu_r)^* W (U\uu_c)\big]_{r,c=1}^j\right) \geq 0.
    \]

    Let $\Pi_{\V_\lambda}$ be the orthogonal projection onto $\V_\lambda$. Averaging with respect to normalized Haar measure gives
    \begin{align}\label{eq:intG_schur_lemma}
        \int_{\G} \y_U\y_U^* \,\mathrm{d}U = \frac{\Pi_{\V_\lambda}}{\dim(\V_\lambda)}.
    \end{align}
    Indeed, the average is supported on $\V_\lambda$ and commutes with the action of $\G$, so Schur's lemma \cite[Corollary~6.27]{Kna16} says that it is a scalar multiple of $\Pi_{\V_\lambda}$. Its trace is one, so the scalar must be $1/\dim(\V_\lambda)$.

    Multiplying both sides of Equation~\eqref{eq:intG_schur_lemma} by $W^{\wedge j}$ and taking traces gives
    \[
        0 \leq \dim(\V_\lambda) \int_{\G} \y_U^* W^{\wedge j} \y_U \,\mathrm{d}U = \Tr(W^{\wedge j}\Pi_{\V_\lambda}).
    \]
    Summing over $\lambda$ and using the fact that $\sum_\lambda \Pi_{\V_\lambda} = I$ shows that $\Tr(W^{\wedge j}) \geq 0$, as desired.
\end{proof}

To give a bit of a sense of how strong Theorem~\ref{thm:bp_eig_garding} is, we now present three quick corollaries of it. The first generalizes Equations~\eqref{eq:one_bp_eigs} to higher values of $k$. The first two corollaries will be used in our proof of Theorem~\ref{thm:main}, and the third will be used to answer a question from \cite{AL26}. All three of these corollaries place bounds on how large the negative eigenvalues of a $k$-block-positive matrix can be compared to its positive eigenvalues.

\begin{corollary}\label{cor:compressed_frobenius}
    Let $1 \leq k < \min\{m,n\}$ be integers and let $W$ be a $k$-block-positive matrix on $\C^m \otimes \C^n$ with eigenvalues $\mu_1 \geq \mu_2 \geq \cdots \geq \mu_{mn}$. Then
    \[
        \sqrt{\sum_{i=j}^{mn} \mu_i^2} \leq \sum_{i=j}^{mn} \mu_i \qquad \text{for all} \qquad j \in \left\{1,2,\ldots,\binom{k+2}{2} - 2\right\}.
    \]
\end{corollary}

\begin{proof}
    By Theorem~\ref{thm:bp_eig_garding} and $j-1$ applications of Lemma~\ref{lem:garding_deletion}, we have
    \[
        \x := (\mu_j, \mu_{j+1}, \ldots, \mu_{mn}) \in \Gamma_{\binom{k+2}{2}-j}^{mn-j+1} \subseteq \Gamma_2^{mn-j+1}.
    \]
    The result follows since $e_1(\x) \geq 0$ and $2e_2(\x) = e_1(\x)^2 - \|\x\|^2 \geq 0$.
\end{proof}

\begin{corollary}\label{cor:squares}
    Let $2 \leq k < \min\{m,n\}$ be integers and let $W$ be a $k$-block-positive matrix on $\C^m \otimes \C^n$ with eigenvalues $\mu_1 \geq \mu_2 \geq \cdots \geq \mu_{mn}$. Let $q := \binom{k+2}{2} - 2$ and suppose that $0 \leq a \leq \Tr(W)/q$. Then
    \[
        \sum_{\mu_i < a} \mu_i(\mu_i-a) \leq \frac{\Tr(W)\big(\Tr(W)-qa\big)}{2q}.
    \]
\end{corollary}

\begin{proof}
    By homogeneity, we may assume without loss of generality that $\Tr(W) = 1$, since otherwise we can divide both $W$ and $a$ by $\Tr(W)$. By Theorem~\ref{thm:bp_eig_garding}, $(\mu_1,\mu_2,\ldots,\mu_{mn}) \in \Gamma_{q+1}^{mn}$. Define
    \[
        d := \sum_{\mu_i < a} \mu_i(\mu_i-a)
    \]
    and assume that $d > 0$, since otherwise the result is trivial. For simplicity of notation, define $e_r := e_r(\mu_1,\mu_2,\ldots,\mu_{mn})$ and let $e_r^{(i)}$ denote the same elementary symmetric polynomial with $\mu_i$ deleted, with the convention that $e_0^{(i)} := 1$. For all $r \in \{2,3,\ldots,q\}$ we have
    \begin{align}\begin{split}\label{ineq:er_der}
        (1-ra)e_r - (r+1)e_{r+1} & = \sum_{i=1}^{mn} \mu_i(\mu_i-a)e_{r-1}^{(i)}\\
        &\geq \sum_{\mu_i<a} \mu_i(\mu_i-a)e_{r-1}^{(i)}\\
        &= d e_{r-1} + \sum_{\mu_i<a} \mu_i^2(a-\mu_i)e_{r-2}^{(i)} \geq d e_{r-1}.
    \end{split}\end{align}
    Indeed, to see the first equality, multiply $e_r = e_r^{(i)} + \mu_i e_{r-1}^{(i)}$ by $\mu_i$ and sum over $i$, using the facts that $\sum_i \mu_i = 1$ and $\sum_i \mu_i e_{r-1}^{(i)} = re_r$. For the second equality, use $e_{r-1}^{(i)} = e_{r-1} - \mu_i e_{r-2}^{(i)}$. Both inequalities follow from Lemma~\ref{lem:garding_deletion}.

    Since $d > 0$, Inequality~\eqref{ineq:er_der} implies inductively that $e_r > 0$ for all $1 \leq r \leq q$ (notice that $ra \leq qa \leq 1$). Furthermore, $re_r \leq e_{r-1}$ for all $2 \leq r \leq q$ (if $r = 2$ then this follows from $2e_2 = 1 - \sum_i \mu_i^2 \leq 1 = e_1$, and if $r \geq 3$ then this follows from Inequality~\eqref{ineq:er_der} with $r$ replaced by $r-1$). In particular, we have $(q-2)e_{q-2} \leq e_{q-3}$. It follows that
    \begin{align}\begin{split}\label{ineq:qeq_ineq1}
        (q-1)e_{q-1} & \leq \big(1-(q-2)a\big)e_{q-2} - d e_{q-3}\\
        & \leq \big(1-(q-2)(a+d)\big)e_{q-2}.
    \end{split}\end{align}

    Now suppose (for the sake of establishing a contradiction) that $2qd > 1-qa$. Then
    \begin{align}\label{ineq:qeq_ineq2}
        \big(1-(q-2)(a+d)\big)e_{q-2} & < \left(\frac{q+2}{2q}\right)e_{q-2} \leq \left(\frac{q-1}{q}\right)e_{q-2},
    \end{align}
    where the first inequality follows from $2qd > 1-qa$ and the second inequality follows from the fact that $k \geq 2$, so $q \geq 4$.
    
    We then have
    \begin{align}\label{ineq:qeq_ineq3}
        qe_q & \leq \big(1-(q-1)a\big)e_{q-1} - d e_{q-2} < \big(1-(q-1)a-qd\big)e_{q-1} < \frac{e_{q-1}}{2},
    \end{align}
    where the first inequality follows from Inequality~\eqref{ineq:er_der} with $r = q-1$, the second inequality follows from combining Inequalities~\eqref{ineq:qeq_ineq1} and~\eqref{ineq:qeq_ineq2} to get $qe_{q-1} < e_{q-2}$, and the third inequality follows from our assumption that $2qd > 1-qa$.
    
    Finally, we have
    \[
        (q+1)e_{q+1} \leq (1-qa)e_q - d e_{q-1} < (1-qa-2qd)e_q < 0,
    \]
    where the first inequality follows from Inequality~\eqref{ineq:er_der} with $r = q$, the second inequality follows from Inequality~\eqref{ineq:qeq_ineq3}, and the third inequality again follows from our assumption that $2qd > 1-qa$. We have thus shown that $e_{q+1} < 0$, which contradicts the fact that $(\mu_1,\mu_2,\ldots,\mu_{mn}) \in \Gamma_{q+1}^{mn}$. It follows that $2qd \leq 1-qa$, which completes the proof.
\end{proof}

In particular, by choosing $a = 0$ in Corollary~\ref{cor:squares}, we obtain the following bound on the Frobenius norm of the negative part $W_-$ of a $k$-block-positive matrix $W$ whenever $k \geq 2$:
\begin{align}\label{eq:neg_part_kpos}
    \|W_-\|_{\textup{F}} \leq \frac{\Tr(W)}{\sqrt{k^2+3k-2}}.
\end{align}

\begin{corollary}\label{cor:capped_eigenvalues}
    Let $1 \leq k < \min\{m,n\}$ be integers and let $W$ be a $k$-block-positive matrix on $\C^m \otimes \C^n$ with eigenvalues $\mu_1 \geq \mu_2 \geq \cdots \geq \mu_{mn}$. Then
    \[
        \sum_{\mu_i > 0} \min\big\{\mu_i,|\mu_{mn}|\big\} \geq \left(\binom{k+2}{2} - 1\right)|\mu_{mn}|.
    \]
\end{corollary}

\begin{proof}
    Define $s := \binom{k+2}{2} - 1$ and $a := |\mu_{mn}|$. We may assume without loss of generality that $\mu_{mn} < 0$, since otherwise the sum on the left is $mna \geq sa$.

    Let $\x \in \mathbb{R}^{mn-1}$ be obtained from the vector of eigenvalues of $W$ by excluding $\mu_{mn}$ and then replacing each of the remaining negative eigenvalues by $0$. In other words,
    \[
        x_i := \max\{\mu_i,0\} \qquad \text{for all} \qquad i \in \{1,2,\ldots,mn-1\}.
    \]
    Since replacing negative eigenvalues of $W$ by $0$ can be done by adding a positive semidefinite matrix to $W$, which preserves $k$-block-positivity, we conclude from Theorem~\ref{thm:bp_eig_garding} that $(\x,-a) \in \Gamma_s^{mn}$. That is,
    \[
        0 \leq e_j(\x,-a) = e_j(\x) - a e_{j-1}(\x)
    \]
    for all $1 \leq j \leq s$, with the convention that $e_0(\x) := 1$. In particular,
    \begin{align}\label{ineq:es_strict_pos}
        e_s(\x) \geq a e_{s-1}(\x) \geq a^2 e_{s-2}(\x) \geq \cdots \geq a^s > 0.
    \end{align}

    Let $\x^{(i)}$ denote $\x$ with its $i$-th entry deleted. Since $x_i e_{s-1}(\x^{(i)})$ is the sum of the terms of $e_s(\x)$ that contain $x_i$, we have
    \[
        sa e_s(\x) = \sum_{i=1}^{mn-1} a x_i e_{s-1}(\x^{(i)}) \leq \sum_{i=1}^{mn-1} \min\{x_i,a\} e_s(\x),
    \]
    where the inequality follows from the facts that $x_i e_{s-1}(\x^{(i)}) \leq e_s(\x)$ and $a e_{s-1}(\x^{(i)}) \leq a e_{s-1}(\x) \leq e_s(\x)$. Dividing both sides by $e_s(\x)$ (which we know from Inequality~\eqref{ineq:es_strict_pos} is strictly positive) completes the proof.
\end{proof}

\subsection{A question of An and Lee}\label{sec:an_lee}

In \cite[Section~VI]{AL26}, An and Lee asked for the largest integer $p$ for which the sum of a state's $p$ smallest eigenvalues being at least as large as its largest eigenvalue implies that it has absolute Schmidt number at most $n-1$. We answer this question by showing that $p = \binom{n+1}{2} - 1$ is optimal. In particular, this answers in the affirmative their question of whether or not $p = 5$ is optimal when $n = 3$.

\begin{corollary}\label{cor:an_lee}
    Let $n \geq 2$ be an integer and let $\rho$ be a quantum state on $\C^n \otimes \C^n$ with eigenvalues $\lambda_1 \geq \lambda_2 \geq \cdots \geq \lambda_{n^2}$. If
    \begin{equation}\label{eq:an_lee}
        \lambda_1 \leq \sum_{i=1}^p \lambda_{n^2+1-i} \qquad \text{where} \qquad p := \binom{n+1}{2} - 1,
    \end{equation}
    then $\rho$ has absolute Schmidt number at most $n-1$. Furthermore, $p$ is the largest integer for which this implication holds.
\end{corollary}

\begin{proof}
    Let $W$ be an $(n-1)$-block-positive matrix on $\C^n \otimes \C^n$ that is not positive semidefinite. Since $W$ has exactly one negative eigenvalue \cite[Proposition~2]{Sar08}, its eigenvalues satisfy $\mu_1 \geq \mu_2 \geq \cdots \geq \mu_{n^2-1} \geq 0 > \mu_{n^2}$. By Corollary~\ref{cor:capped_eigenvalues}, we have
    \[
        \sum_{i=1}^{n^2-1} \min\big\{\mu_i,|\mu_{n^2}|\big\} \geq p|\mu_{n^2}|.
    \]
    Equivalently,
    \[
        \sum_{i=p+1}^{n^2-1} \min\big\{\mu_i,|\mu_{n^2}|\big\} \geq \sum_{i=1}^p \left(|\mu_{n^2}|-\min\big\{\mu_i,|\mu_{n^2}|\big\}\right).
    \]
    Since $\lambda_{n^2+1-i} \geq \lambda_{n^2+1-p}$ whenever $i > p$, and the reverse inequality holds whenever $i \leq p$, it follows that
    \begin{align*}
        \sum_{i=p+1}^{n^2-1} \min\big\{\mu_i,|\mu_{n^2}|\big\}\lambda_{n^2+1-i} & \geq \sum_{i=p+1}^{n^2-1} \min\big\{\mu_i,|\mu_{n^2}|\big\}\lambda_{n^2+1-p} \\
        & \geq \sum_{i=1}^p \left(|\mu_{n^2}|-\min\big\{\mu_i,|\mu_{n^2}|\big\}\right)\lambda_{n^2+1-p} \\
        & \geq \sum_{i=1}^p \left(|\mu_{n^2}|-\min\big\{\mu_i,|\mu_{n^2}|\big\}\right)\lambda_{n^2+1-i}.
    \end{align*}
    Thus
    \begin{align*}
        \sum_{i=1}^{n^2} \mu_i \lambda_{n^2+1-i} & \geq \mu_{n^2}\lambda_1 + \sum_{i=1}^{n^2-1} \min\big\{\mu_i,|\mu_{n^2}|\big\}\lambda_{n^2+1-i} \\
        & \geq |\mu_{n^2}|\left(-\lambda_1 + \sum_{i=1}^p \lambda_{n^2+1-i}\right) \geq 0,
    \end{align*}
    where the last inequality follows from Inequality~\eqref{eq:an_lee}. It follows from \cite[Equation~(1)]{AL26} that $\rho$ has absolute Schmidt number at most $n-1$.

    The fact that the implication does not hold for any larger value of $p$ was noted in \cite[Section~VI]{AL26}.
\end{proof}

\subsection{A sufficient condition for absolute Schmidt number}\label{sec:dual_garding}

We now use standard duality techniques to turn Theorem~\ref{thm:bp_eig_garding} into a sufficient condition for absolute Schmidt number. To this end, for positive integers $s \leq d$ consider the dual cone
\[
    \big(\Gamma_s^d\big)^\circ := \left\{ \y \in \mathbb{R}^d : \x \cdot \y \geq 0 \text{ for all } \x \in \Gamma_s^d \right\}.
\]

\begin{corollary}\label{cor:abs_sn}
    Let $1 \leq k < \min\{m,n\}$ be integers and let $\rho$ be a state on $\C^m \otimes \C^n$ with eigenvalues $\lambda_1 \geq \lambda_2 \geq \cdots \geq \lambda_{mn}$. Define $s := \binom{k+2}{2}-1$. If
    \[
        (\lambda_1, \lambda_2, \ldots, \lambda_{mn}) \in \big(\Gamma_s^{mn}\big)^\circ
    \]
    then $\rho$ has absolute Schmidt number at most $k$.
\end{corollary}

\begin{proof}
    Let $\mu_1 \geq \mu_2 \geq \cdots \geq \mu_{mn}$ be the eigenvalues of a $k$-block-positive matrix $W$, so that $(\mu_1, \mu_2, \ldots, \mu_{mn}) \in \Gamma_s^{mn}$ by Theorem~\ref{thm:bp_eig_garding}. For every unitary matrix $U$, \cite[Problem~III.6.14]{Bha97} tells us that
    \[
        \tr(WU\rho U^*) \geq \sum_{i=1}^{mn} \mu_i\lambda_{mn-i+1} \geq 0,
    \]
    since $(\lambda_1, \lambda_2, \ldots, \lambda_{mn}) \in \big(\Gamma_s^{mn}\big)^\circ$. The result follows by Schmidt number duality \cite{TH00,SBL01}.
\end{proof}

When $k = 1$, it is known \cite[Theorem~6]{JMPP22} that
\[
    \big(\Gamma_2^{mn}\big)^\circ = \left\{ \y \in \mathbb{R}^{mn} : \left(\sum_{i=1}^{mn}y_i\right)^2 \geq (mn-1)\|\y\|^2 \ \text{and} \ y_i \geq 0 \ \text{for all} \ i \right\}.
\]
This is exactly equivalent to the Gurvits--Barnum condition $\tr(\rho^2) \leq 1/(mn-1)$ for absolute separability \cite{GB02}. 

When $k \geq 2$, testing membership in $\big(\Gamma_s^{mn}\big)^\circ$ is less intuitive. However, a polynomial-size semidefinite program for this purpose was developed in \cite[Propositions~1D, 2D and 3D]{SP15}. MATLAB code that implements this semidefinite program via CVX \cite{GB20}, and thus makes Corollary~\ref{cor:abs_sn} effective in practice, is provided at \cite{Reg26}.

\subsection{An optimal purity bound for absolute Schmidt number}\label{sec:purity}

Another particularly simple consequence of Corollary~\ref{cor:abs_sn} is a sufficient condition for absolute Schmidt number that depends only on the \emph{purity} $\Tr(\rho^2)$ of the state. More specifically, we determine the largest Frobenius ball of quantum states centered at the maximally mixed state that have absolute Schmidt number at most $k$, answering a question raised in \cite[Section~VI]{MMGM26}.

\begin{theorem}\label{thm:purity}
    Let $1 \leq k < \min\{m,n\}$ be integers and let $\rho$ be a quantum state on $\C^m \otimes \C^n$. If
    \begin{equation}\label{eq:purity}
        \Tr(\rho^2) \leq \frac{1}{mn-\binom{k+2}{2}+2}
    \end{equation}
    then $\rho$ has absolute Schmidt number at most $k$. Furthermore, the constant on the right-hand side of Inequality~\eqref{eq:purity} is the largest possible.
\end{theorem}

\begin{proof}
    Let $s := \binom{k+2}{2}-1$ and let $\lambda_1 \geq \lambda_2 \geq \cdots \geq \lambda_{mn}$ be the eigenvalues of $\rho$. Since
    \[
        \sum_{i=1}^{mn}\lambda_i^2 = \Tr(\rho^2) \leq \frac{1}{mn-s+1},
    \]
    it follows from \cite[Lemma~36]{JLRS26} that
    \[
        (\lambda_1,\lambda_2,\ldots,\lambda_{mn}) \in \big(\Gamma_s^{mn}\big)^\circ.
    \]
    Corollary~\ref{cor:abs_sn} thus tells us that $\rho$ has absolute Schmidt number at most $k$.

    To see that the bound is optimal, identify $\C^m \otimes \C^n$ with the space of $m \times n$ matrices and let $\S$ be the subspace of matrices whose leading $(k+1) \times (k+1)$ submatrix is upper triangular with diagonal entries $a,b,b,\ldots,b$ for some $a,b \in \C$. Then
    \[
        \dim(\S) = mn-\binom{k+1}{2}-(k-1) = mn-s+1.
    \]
    Since the determinant of this submatrix is $ab^k$, every member of $\S$ of Schmidt rank at most $k$ has either its $(1,1)$-entry or its $(2,2)$-entry equal to zero. As a result, every quantum state $\sigma$ with $\operatorname{range}(\sigma) \subseteq \S$ and Schmidt number at most $k$ satisfies
    \begin{align}\label{eq:sigma_matrix_entry}
        (\e_1 \otimes \e_1)^*\sigma(\e_2 \otimes \e_2) = 0,
    \end{align}
    where $\e_j$ is the $j$-th standard basis vector.

    However, by mixing the maximally mixed state on $\S$ with an arbitrarily small amount of the projection onto
    \[
        \frac{1}{\sqrt{k+1}}\left(\sum_{i=1}^{k+1}\e_i \otimes \e_i\right) \in \S,
    \]
    we obtain a state supported on $\S$ for which the matrix entry~\eqref{eq:sigma_matrix_entry} is nonzero. Since this state will have purity slightly exceeding that of the maximally mixed state on $\S$, which is $1/(mn-s+1)$, this completes the proof of optimality.
\end{proof}

In particular, when $k = 1$ we recover the Gurvits--Barnum bound $\Tr(\rho^2) \leq 1/(mn-1)$ for absolute separability \cite{GB02}. When $k = 2$ and $m = n = 3$, this result shows that every state with $\Tr(\rho^2) \leq 1/5$ has absolute Schmidt number at most $2$ (and the constant $1/5$ is optimal), thus improving upon the bound of $1/8$ from \cite[Theorem~4]{MMGM26}.

\section{Proof of Theorem~\ref{thm:main}}\label{sec:proof}

We now present the proof of Theorem~\ref{thm:main}. It relies on some technical lemmas, whose proofs are given in Appendix~\ref{app:estimates}.

\begin{proof}[Proof of Theorem~\ref{thm:main}.]
    Assume without loss of generality that $m \leq n$. Since the theorem is already known when $m \leq 3$ \cite[Theorem~V.4]{HLLMH18}, we can furthermore assume that $m \geq 4$. It suffices to show that $\tr(\rho W)\geq 0$ for every APPT matrix $\rho$ and every $2$-block-positive matrix $W$ on $\C^m \otimes \C^n$. This is trivial if $W$ is positive semidefinite, so assume without loss of generality that $W$ has a negative eigenvalue and is scaled so that $\tr(W) = 1$.

    Fix a spectral decomposition
    \[
        W = \sum_{j=1}^{mn}\mu_j\vv_j\vv_j^*,
    \]
    where $\mu_1 \geq \mu_2 \geq \cdots \geq \mu_{mn}$ are the eigenvalues of $W$, and the eigenvectors $\vv_j$ form an orthonormal basis of $\C^m \otimes \C^n$. By Lemma~\ref{lem:energy}, we can write $W=U+L$, where $U$ and $L$ are diagonal in this basis, $U$ is positive semidefinite, and $L\vv_1 = \0$. Writing $L_+$ for the positive part of $L$, define
    \[
        \beta := \tr(U), \qquad f:=\|L\|_{\textup{F}} \qquad \text{and} \qquad t:=\tr(L_+),
    \]
    so that $t$ is the sum of the positive eigenvalues of $L$. The lemma gives the inequalities
    \[
        1/2 \leq \beta < 1, \qquad 4f^2 \leq 1-\beta, \qquad \text{and} \qquad 2t^2 \leq m(1-\beta).
    \]
    It follows that
    \begin{align*}
        \frac{f^2}{\beta}+\frac{t^2}{(m-1)(2-\beta)} & \leq (1-\beta)\left(\frac{1}{4\beta} + \frac{m}{2(m-1)(2-\beta)}\right) \\
        & \leq (1-\beta)\left(\frac{1}{2}+\frac{m}{3(m-1)}\right).
    \end{align*}
    Indeed, the second inequality can be seen by noting that the function
    \[
        \beta \mapsto \frac{1}{4\beta} + \frac{m}{2(m-1)(2-\beta)}
    \]
    is maximized on $[1/2,1]$ at $\beta = 1/2$, with maximum value $1/2 + m / (3(m-1))$. Lemma~\ref{lem:interval} thus gives $\tr(\rho W) \geq 0$, as desired.
\end{proof}

\section*{Acknowledgements}

This work was developed with substantial help from AI tools. Each of GPT Astra 6.3, Claude Sonnet 5.5, and Claude Fable 5.2 was used in the development of Theorem~\ref{thm:main}, editorial revision of the manuscript, and writing the Lean proof described in Appendix~\ref{app:lean}. The authors verified and simplified all proofs, and take full responsibility for their correctness. N.J.\ acknowledges support from NSERC Discovery Grant number RGPIN-2022-04098.

\bibliographystyle{alpha}
\begingroup
\raggedright
\bibliography{ref}
\endgroup

\appendix
\section{Technical lemmas}\label{app:estimates}

The proof of Theorem~\ref{thm:main} depended on some technical lemmas that we now prove. Throughout this appendix, we use the notation of Section~\ref{sec:proof}. In particular, $4 \leq m \leq n$ are integers and $W$ is a $2$-block-positive matrix with $\Tr(W) = 1$ and at least one negative eigenvalue. For a Hermitian matrix $X$, we use the notation $X \succeq 0$ to denote positive semidefiniteness of $X$.

\begin{lemma}\label{lem:trace_norm_bound}
    Let $W$ be a $2$-block-positive matrix on $\C^m \otimes \C^n$ ($4 \leq m \leq n$) with eigenvalues $\mu_1 \geq \mu_2 \geq \cdots \geq \mu_{mn}$ and $\Tr(W) = 1$. Then
    \[
        \left(\sum_{i=2}^{mn}|\mu_i|\right)^2 \leq m(1-\mu_1).
    \]
\end{lemma}

\begin{proof}
    Let $\vv_1,\vv_2,\ldots,\vv_{mn}$ be an orthonormal basis of eigenvectors of $W$ corresponding to the eigenvalues $\mu_1 \geq \mu_2 \geq \cdots \geq \mu_{mn}$, respectively. Define
    \[
        S := \sum_{i=2}^{mn}\operatorname{sgn}(\mu_i)\vv_i\vv_i^* \qquad \text{and} \qquad \tau := \Tr(WS) = \sum_{i=2}^{mn}|\mu_i|,
    \]
    where $\operatorname{sgn}(\mu_i)$ is the sign of $\mu_i$ with the convention that $\operatorname{sgn}(0) = 0$.

    For each $1 \leq r \leq m$, let $P_r := \e_r\e_r^* \otimes I_n$ and $V_r := I - \tau P_rS$. Since every vector in the range of $P_r$ has Schmidt rank at most $1$, $V_r$ sends every product vector to a vector of Schmidt rank at most $2$. It follows that $V_r^*WV_r$ is $1$-block-positive. Since $V_r\vv_1 = \vv_1$, Corollary~\ref{cor:compressed_frobenius} gives
    \begin{align*}
        \mu_1 = \vv_1^*V_r^*WV_r\vv_1 & \leq \big\|V_r^*WV_r\big\|_{\textup{F}} \\
        & \leq \Tr\big(V_r^*WV_r\big) \\
        & = 1 - 2\tau\Tr(P_rWS) + \tau^2\Tr\big(P_rWP_rS^2\big) \\
        & \leq 1 - 2\tau\Tr(P_rWS) + \tau^2\Tr(P_rW),
    \end{align*}
    where the second equality follows from the fact that $W$ and $S$ commute, and the final inequality follows from the fact that both $P_rWP_r$ and $I-S^2$ are positive semidefinite.

    Summing over $r$ and using the fact that $\sum_{r=1}^m P_r = I$ gives
    \[
        m\mu_1 \leq m - 2\tau\Tr(WS) + \tau^2\Tr(W) = m-\tau^2,
    \]
    which completes the proof.
\end{proof}

\begin{lemma}\label{lem:energy}
    Let $W$ be a $2$-block-positive matrix on $\C^m \otimes \C^n$ ($4 \leq m \leq n$) with $\Tr(W) = 1$ and at least one negative eigenvalue. Let $\vv_1$ be a unit eigenvector of $W$ corresponding to its largest eigenvalue. There exist matrices $U$ and $L$, diagonal in an eigenbasis of $W$, such that
    \[
        W = U + L, \qquad U \succeq 0, \qquad \text{and} \qquad L\vv_1 = \0.
    \]
    Furthermore, if we define
    \[
        \beta := \tr(U), \qquad f := \|L\|_{\textup{F}}, \qquad \text{and} \qquad t := \tr(L_+),
    \]
    then
    \[
        1/2 \leq \beta < 1, \qquad 4f^2 \leq 1-\beta, \qquad \text{and} \qquad 2t^2 \leq m(1-\beta).
    \]
\end{lemma}

\begin{proof}
    We construct $L$ by setting aside the largest eigenvalue of $W$ and capping each of its remaining eigenvalues at some common value $a$. More precisely, define
    \[
        L := \sum_{j=2}^{mn}\min\{\mu_j,a\}\vv_j\vv_j^* \qquad \text{and} \qquad U := W-L,
    \]
    where $a$ is the largest number in the interval $[0,1/4]$ for which
    \begin{align}\label{eq:beta_12_ineq}
        \beta = \mu_1 + \sum_{j=2}^{mn}(\mu_j-a)_+ \geq \frac{1}{2}.
    \end{align}
    Such an $a$ exists by continuity, since taking $a = 0$ gives $\beta > 1$. Clearly $U \succeq 0$ and $L\vv_1 = \0$.
    
    Since $a < \mu_1$ (otherwise $\beta = \mu_1 \leq 1/4$), applying Corollary~\ref{cor:squares} with $k = 2$ gives
    \begin{align*}
        f^2 = \Tr\big(L^2\big) & = a\tr(L) + \tr\big(L^2-aL\big) \\
        & = a(1-\beta) + \sum_{\mu_i < a}\mu_i(\mu_i - a) \\
        & \leq a(1-\beta) + \frac{1-4a}{8} = \frac{1-\beta}{4},
    \end{align*}
    where the last equality follows from the fact that either $a = 1/4$ or equality holds in Inequality~\eqref{eq:beta_12_ineq}, so $\beta = 1/2$. Since $W$ has a negative eigenvalue, we have $f > 0$, so the preceding inequality implies that $\beta < 1$.
    
    To bound $t$, we first show that $2\beta - 1 \leq \mu_1$. This is immediate if $\beta = 1/2$, so suppose that $\beta > 1/2$ and thus $a = 1/4$. By Corollary~\ref{cor:compressed_frobenius} with $j = 3$, we have $1-\mu_1-\mu_2 = \sum_{i=3}^{mn} \mu_i \geq 0$. In particular, $\mu_i \leq \mu_2 \leq 1/2$ for all $i \geq 2$. Since $(x-1/4)_+\leq 4\min\{x,1/4\}^2$ whenever $x\leq 1/2$, we have
    \[
        \beta-\mu_1 = \sum_{j=2}^{mn}(\mu_j-1/4)_+ \leq 4\sum_{j=2}^{mn}\min\{\mu_j,1/4\}^2 = 4f^2 \leq 1-\beta,
    \]
    as desired.
    
    The positive eigenvalues of $W$ sum to $\beta+t$, so Lemma~\ref{lem:trace_norm_bound} gives
    \[
        2(\beta+t)-1-\mu_1 = \sum_{i=2}^{mn}|\mu_i| \leq \sqrt{m(1-\mu_1)}.
    \]
    Since $0 \leq 1-\mu_1 \leq 2(1-\beta) \leq 1$ and the function $x \mapsto \sqrt{mx}-x$ is increasing on $[0,1]$ for $m \geq 4$, it follows that
    \begin{align*}
        2t & \leq \sqrt{m(1-\mu_1)}-(1-\mu_1)+2(1-\beta) \leq \sqrt{2m(1-\beta)},
    \end{align*}
    which completes the proof.
\end{proof}

\begin{lemma}\label{lem:interval}
    Let $W$ be a $2$-block-positive matrix on $\C^m \otimes \C^n$ ($4 \leq m \leq n$) with $\Tr(W) = 1$ and at least one negative eigenvalue. Let $U$, $L$, $\beta$, $f$, and $t$ be as in the statement of Lemma~\ref{lem:energy}. If
    \[
        \frac{f^2}{\beta}+\frac{t^2}{(m-1)(2-\beta)} \leq (1-\beta)\left(\frac{1}{2}+\frac{m}{3(m-1)}\right),
    \]
    then $\tr(W\rho) \geq 0$ for every APPT matrix $\rho$ on $\C^m \otimes \C^n$.
\end{lemma}

\begin{proof}
    Denote the eigenvalues of $\rho$ by $\lambda_1 \geq \lambda_2 \geq \cdots \geq \lambda_{mn}$. As in the proof of Corollary~\ref{cor:abs_sn}, we have
    \[
        \tr(W\rho) \geq \sum_{j=1}^{mn} \mu_j\lambda_{mn+1-j}.
    \]
    Since every unitary conjugate of $\rho$ is APPT, it thus suffices to consider the case
    \[
        \rho = \sum_{j=1}^{mn}\lambda_{mn+1-j}\vv_j\vv_j^*,
    \]
    in which equality holds. Since $L\vv_1 = \0$, the smallest eigenvalue $\lambda_{mn}$ of $\rho$ makes no contribution to $\tr(L\rho)$.
    
    We will use the APPT condition as in \cite{Hil07}. If a possibly unnormalized vector $\x$ has Schmidt coefficients $z_0$, $z_1$, $\ldots$, $z_{m-1}$, the eigenvalues of the partial transpose $(\x\x^*)^\Gamma$ are the squares $z_i^2$, the pairs $\pm z_i z_j$ with $i<j$, and zeros. Since $\tr(V\rho V^*(\x\x^*)^\Gamma)\geq 0$ for every unitary $V$, we may pair these eigenvalues with those of $\rho$ in any order.
    
    Let $p := \binom{m}{2}$. Taking all $m$ Schmidt coefficients equal to $1$ gives $p$ eigenvalues equal to $-1$ and $p+m$ equal to $1$. Pairing these with the largest and smallest eigenvalues of $\rho$, respectively, as in the proof of \cite[Theorem~4.1]{CNY12}, gives
    \[
        p\lambda_p\leq\sum_{i=1}^p\lambda_i \leq\sum_{i=1}^{p+m}\lambda_{mn+1-i} \leq (p+m)\lambda_{mn-p-m+1}.
    \]
    Since $\lambda_1>0$, we may scale $\rho$ so that $\lambda_{mn-p-m+1}=1$. Then $1\leq\lambda_p\leq 1+m/p=1+2/(m-1)$.
    
    Set aside $\lambda_{mn}$ and pair the remaining eigenvalues from opposite ends of the spectrum, repeating $\lambda_p$ once we have used the $p$ largest eigenvalues. This gives the nested intervals
    \[
        [\lambda_{mn-i},\max\{\lambda_i,\lambda_p\}],\qquad 1\leq i\leq p+m-1,
    \]
    whose lengths we denote by $y_1 \geq y_2 \geq \cdots \geq y_{p+m-1}$. The last interval is $[1,\lambda_p]$.
    
    For any $w$ with $\lambda_p-1\leq w\leq y_{m-1}$, we can insert an interval $[b,b+w]$ into this nested family by interpolating the endpoints of two consecutive intervals. Let $\mathbf{r}$ be the vector with entries $r_i:=(y_i-w)_+$. By nesting, the distances of the two endpoints of the $i$th interval to $[b,b+w]$ sum to $r_i$, so their squares sum to at most $r_i^2$. Every $\lambda_i$ with $i<mn$ outside $[1,\lambda_p]$ occurs among these endpoints, with its multiplicity. Thus
    \[
        \sum_{i=1}^{mn-1}\operatorname{dist}(\lambda_i,[b,b+w])^2 \leq \|\mathbf{r}\|^2,
    \]
    where $\operatorname{dist}(x,I) := \min_{y \in I}\{|x-y|\}$ denotes the distance from $x$ to the closed interval $I$.
    
    In the pairing with $L$, replace each of $\lambda_1,\ldots,\lambda_{mn-1}$ by its nearest point in $[b,b+w]$. By the Cauchy--Schwarz inequality, this changes the trace by at most $f\|\mathbf{r}\|$. If all the replacements were $b+w$, the pairing would be $(b+w)\tr(L)=(b+w)(1-\beta)$. Moving each down by at most $w$ can decrease the pairing only on the positive eigenvalues of $L$, so the total decrease is at most $wt$. Since $b+w\geq\lambda_p$ and $\tr(U\rho) \geq \lambda_{mn}\tr(U) = \beta\lambda_{mn}$, we obtain
    \[
        \tr(W\rho) \geq \beta\lambda_{mn}+(1-\beta)\lambda_p-f\|\mathbf{r}\|-wt.
    \]
    By Young's inequality and the hypothesis of the lemma,
    \begin{align*}
        f\|\mathbf{r}\| + wt & \leq \frac{f^2}{\beta}+\frac{t^2}{(m-1)(2-\beta)} + \frac{\beta}{4}\|\mathbf{r}\|^2 + \frac{(m-1)(2-\beta)}{4}w^2 \\
        & \leq \frac{\beta}{4}\big(\|\mathbf{r}\|^2+(m-1)w^2\big) + (1-\beta)\left(\frac{1}{2} + \frac{m}{3(m-1)} + \frac{m-1}{2}w^2\right).
    \end{align*}
    It therefore suffices to find $w$ so that
    \begin{align}
        \frac{m-1}{2}w^2 & \leq \lambda_p - \frac{1}{2} - \frac{m}{3(m-1)}\label{eq:width}
    \end{align}
    and
    \begin{align}
        (m-1)w^2+\|\mathbf{r}\|^2 & \leq 4\lambda_{mn}.\label{eq:distance}
    \end{align}
    
    We claim that choosing $w$ to be the point of $[\lambda_p-1,y_{m-1}]$ nearest to $1/(2(\sqrt m+1))$ works. Indeed, we then have
    \[
        \left(\frac{m-1}{2}\right)w^2 \leq \left(\frac{m-1}{2}\right)(\lambda_p-1)^2+\frac{(\sqrt m-1)^2}{8(m-1)} \leq \lambda_p-1+\frac{m-3}{6(m-1)},
    \]
    which proves Inequality~\eqref{eq:width}. Here we used $(m-1)(\lambda_p-1) \leq 2$ and $(\sqrt m-1)^2 \leq m-3$ for $m\geq 4$.
    
    To prove Inequality~\eqref{eq:distance} (and thus complete the proof of the lemma), take Schmidt coefficients $2,z_1,\ldots,z_{m-1}$. Pair the square $4$ with $\lambda_{mn}$ and each $z_i^2$ with $\lambda_{mn-p-i}$. Pairing the negative and positive copies of a product with $\lambda_\ell$ and $\lambda_{mn-\ell}$, respectively, contributes minus $y_\ell$ times that product to the trace. These assignments use distinct indices since $2p+m=m^2\leq mn$.
    
    Use the first $m-1$ gaps $y_i$ for the products $2z_i$. The APPT condition says that $4\lambda_{mn}$ is at least the sum of
    \[
        2y_i z_i-\lambda_{mn-p-i}z_i^2 = y_i^2-(z_i-y_i)^2+(1-\lambda_{mn-p-i})z_i^2
    \]
    over $1\leq i<m$, plus the sum of the remaining products $z_i z_j$ ($1\leq i<j<m$) multiplied by the gaps $y_m,\ldots,y_p$ in any order.
    
    Taking $z_i=y_i$ makes the subtracted squares vanish. However, we also want to account for $r_\ell^2$ when $\ell\geq m$. Since $r_\ell^2\leq r_m r_\ell$ for these indices, we will raise just enough of the $z_i$ to make the products paired with gaps exceeding $w$ at least $r_m$.
    
    Let $h$ be the number of gaps among $y_m,\ldots,y_p$ that exceed $w$, and let $k\geq 2$ be the least integer with $\binom{k}{2}\geq h$. Since $p-m+1=\binom{m-1}{2}$, we have $k\leq m-1$. Set
    \[
        z_i := \begin{cases} \max\{y_i,\sqrt{r_m}\} & \text{if }1\leq i\leq k, \\
        y_i & \text{if }k < i < m.\end{cases}
    \]
    Assign the $h$ gaps exceeding $w$ among $y_m,\ldots,y_p$ to distinct products $z_i z_j$ with $1\leq i<j\leq k$. These gaps sum to $wh+\sum_{\ell=m}^p r_\ell$, and each corresponding product is at least $r_m$. Furthermore,
    \[
        r_{p+i}=(\lambda_p-\lambda_{mn-p-i}-w)_+\leq 1-\lambda_{mn-p-i}
    \]
    since $w\geq\lambda_p-1$. If any $r_{p+i}>0$, then $y_p>w$, so $k=m-1$ and every $z_i^2\geq r_m$. Combining these estimates gives
    \[
        4\lambda_{mn}\geq\sum_{i=1}^{m-1}\big(y_i^2-(z_i-y_i)^2\big) + r_m\left(wh+\sum_{\ell\geq m}r_\ell\right).
    \]
    
    It remains to bound the cost of raising the $z_i$. Whenever $z_i>y_i$, we have $r_m>0$, so $w<y_m\leq y_{m-1}$ and our choice of $w$ gives $2w(\sqrt m+1)\geq 1$. Since $y_i\geq w+r_m$, we have
    \[
        (z_i-y_i)^2\leq z_i^2-y_i^2\leq r_m-(w+r_m)^2 \leq (1-4w)r_m\leq 2w(\sqrt m-1)r_m.
    \]
    If $k > 2$ then $h > \binom{k-1}{2}$ by minimality. Thus $h \geq (k-2)^2/2$ for all $k \geq 2$, so
    \[
        h+2(m-1)-2k(\sqrt m-1) \geq \frac{1}{2}(k-2\sqrt m)^2 \geq 0.
    \]
    Consequently $\sum_{i=1}^{m-1}(z_i-y_i)^2\leq wr_m(h+2(m-1))$. Substituting into the preceding bound on $4\lambda_{mn}$ and using $y_i = w+r_i$ for $i < m$ gives
    \begin{align*}
        4\lambda_{mn} & \geq \sum_{i=1}^{m-1}(w+r_i)^2 - 2(m-1)wr_m + r_m\left(\sum_{\ell\geq m}r_\ell\right) \geq (m-1)w^2 + \|\mathbf{r}\|^2,
    \end{align*}
    where the last inequality follows from $r_1 \geq r_2 \geq \cdots \geq r_{p+m-1}$. This proves Inequality~\eqref{eq:distance} and completes the proof.
\end{proof}

\section{Formal verification}\label{app:lean}

We formally verified Theorem~\ref{thm:main} in Lean 4 (version 4.34.1) with Mathlib (commit \texttt{d13f23b723b8}). The complete formalization, including instructions for reproducing the verification, is available at \cite{Reg26}.

More specifically, the declaration \texttt{SN2.main} proves that, for all positive integers $m$ and $n$, every absolutely PPT matrix $\rho$ on $\C^m \otimes \C^n$, and every unitary matrix $U$ on $\C^m \otimes \C^n$, there exist vectors $\x_1,\x_2,\ldots,\x_r \in \C^m \otimes \C^n$ such that
\[
    U\rho U^* = \sum_{j=1}^r \x_j\x_j^*,
\]
where each $\x_j$ is the sum of two product vectors.

The formal proof follows the argument presented in this paper, with some minor differences in the proofs of intermediate results. The proof of Theorem~\ref{thm:main} depends only on the three standard Lean axioms \texttt{propext}, \texttt{Classical.choice}, and \texttt{Quot.sound}. No \texttt{sorry}, additional axioms, or \texttt{native\_decide} are used. As an additional check, all $117$ modules of the formalization have been verified using \texttt{leanchecker}, which rechecks the compiled proof terms using Lean's kernel in a separate process.

\end{document}